\documentclass{midl} 

\newcommand{\resultpair}[2]{\ensuremath{\vcenter{\hbox{\shortstack[c]{{#1}\\{#2}}}}}}
\usepackage{booktabs}
\usepackage{placeins}
\usepackage{tikz}
\usepackage{colortbl}
\definecolor{DenseNetRow}{HTML}{EFEFEF}
\definecolor{DenseMambaRow}{HTML}{E5F3E8}
\definecolor{nnMambaRow}{HTML}{FFF3CD}
\definecolor{AucHigher}{HTML}{9D302B}
\definecolor{AucLower}{HTML}{2347B5}
\providecommand*{\subfloat}{\subfigure}

\usetikzlibrary{arrows.meta}
\jmlrvolume{-- Under Review}
\jmlryear{2027}
\jmlrworkshop{Full Paper -- MIDL 2027 submission}
\editors{Under Review for MIDL 2027}

\title[ST-DCT for IPMN Risk Assessment]{Soft-Thresholded 3D DCT Encoding for Identifying High-Risk IPMN on MRI}

\midlauthor{\Name{Hongyi Pan\nametag{$^{1}$}} \Email{hongyi.pan@northwestern.edu}\\
	\Name{Halil Ertugrul Aktas\nametag{$^{1}$}} \Email{halilertugrul.aktas@northwestern.edu}\\
	\Name{Ziliang Hong\nametag{$^{1}$}} \Email{ZiliangHong2029@u.northwestern.edu}\\
	\Name{Gorkem Durak\nametag{$^{1}$}} \Email{gorkem.durak@northwestern.edu}\\
	\Name{Zhixiang Wang\nametag{$^{1}$}} \Email{zhixiang.wang@northwestern.edu}\\
	\Name{Barbaros Selnur Erdal\nametag{$^{2}$}} \Email{erdal.barbaros@mayo.edu}\\
	\Name{Candice W. Bolan\nametag{$^{2}$}} \Email{bolan.candice@mayo.edu}\\
	\Name{Michael B. Wallace\nametag{$^{3}$}} \Email{Wallace.Michael@mayo.edu}\\
	\Name{Ulas Bagci\nametag{$^{1}$}} \Email{ulas.bagci@northwestern.edu}\\
	\addr $^{1}$ Department of Radiology,
	Northwestern University, Chicago, IL, USA\\
	\addr $^{2}$ Department of Radiology, Mayo Clinic Florida, Jacksonville, FL, USA\\
	\addr $^{3}$ Division of Gastroenterology and Hepatology, Mayo Clinic Florida, Jacksonville, FL, USA
}

\begin{document}
	
	\maketitle
	
	\begin{abstract}
		Identifying high-risk intraductal papillary mucinous neoplasms (IPMNs) on MRI helps guide the choice between pancreatic resection and surveillance. We developed two soft-thresholded 3D discrete cosine transform (ST-DCT) encoders to capture global intensity patterns across the pancreatic MRI crop. ST-DCT-Scale learns a scaling weight for each low-frequency DCT coefficient before soft thresholding, and ST-DCT-MLP uses a multilayer perceptron (MLP) to combine thresholded coefficients with three band-energy fractions. We evaluated both encoders with DenseNet121 on the Cyst-X IPMN classification dataset. Single-modality models used T1-weighted (T1W) or T2-weighted (T2W) MRI, and paired T1W/T2W models used early or late fusion. Each encoder increased the trainable parameter count of DenseNet121 by less than 0.08\%. ST-DCT-Scale raised mean internal AUC on T2W MRI from 81.28\% to 83.18\% and global AUC across held-out centers from 77.49\% to 80.60\%. ST-DCT-MLP raised mean internal AUC for early fusion from 80.79\% to 82.87\% and external global AUC from 78.06\% to 78.40\%. ST-DCT offers a parameter-efficient way to combine global frequency information with spatial features for IPMN risk classification.
	\end{abstract}
	
	
	\section{Introduction}
	
	Pancreatic MRI can reveal an intraductal papillary mucinous neoplasm (IPMN) before invasive cancer develops. Many IPMNs remain indolent for years, however, so the decision to recommend resection depends on whether a lesion is likely to harbor high-grade dysplasia or invasive carcinoma. An enhancing mural nodule or a dilated main pancreatic duct can raise suspicion, but these findings do not always distinguish high-risk from low-grade disease~\cite{ohtsuka2024international}. A more reliable estimate of risk from MRI could help identify patients who would benefit from resection while sparing others an unnecessary pancreatic operation.
	
	In our previous work, we collected and curated the Cyst-X dataset for MRI-based IPMN risk stratification~\cite{pan2025cyst}. To our knowledge, Cyst-X remains the largest public multicenter MRI benchmark for this task as of December 2026. It includes 1,461 T1-weighted (T1W) and T2-weighted (T2W) MRI volumes from 764 patients across seven centers, with radiologist-defined pancreatic regions of interest (ROIs). We benchmarked standard 3D convolutional neural networks (CNNs) for distinguishing high-risk IPMN from low-risk IPMN, benign non-IPMN findings, and normal pancreata. In the present study, we investigated whether incorporating global intensity information from the pancreatic ROI into DenseNet121 could improve IPMN risk classification.
	
	We introduce ST-DCT-Scale and ST-DCT-MLP, two soft-thresholded 3D discrete cosine transform (ST-DCT) encoders for pancreatic MRI. We chose the DCT~\cite{ahmed1974discrete} because its fixed cosine basis separates intensity variations by spatial scale, with low-frequency coefficients capturing broad contrast patterns across the ROI. Both encoders learn a soft threshold for each low-frequency DCT coefficient. ST-DCT-Scale scales these coefficients before soft thresholding. ST-DCT-MLP combines the thresholded coefficients with three band-energy fractions using a multilayer perceptron. Our experiments on Cyst-X showed that the ST-DCT encoders can improve the AUC of DenseNet121 with a negligible increase in trainable parameters.
	
	\section{Related Work}
	
	\noindent\textbf{Deep learning in pancreatic imaging:} Deep learning has been applied to pancreatic imaging for cyst classification, detection, segmentation, and risk stratification. On computed tomography (CT), \cite{dmitriev2017classification} combined a CNN with a random forest to identify pancreatic cyst subtypes, while \cite{dai2025deep} combined Mamba with YOLOv10 to detect pancreatic cystic neoplasms. More recently, \cite{yuan2025deep} developed and evaluated a deep learning model for stratified diagnosis of pancreatic cystic neoplasms in a multicenter setting. On MRI, \cite{corral2019deep} used deep learning to classify IPMNs, and \cite{yao2023radiomics} combined deep learning predictions with radiomic features derived from multiple MRI contrasts for IPMN risk stratification. A recent multicenter study further evaluated radiomics, deep learning, and their combination for IPMN malignancy risk stratification~\cite{bejar2026multi}. A multicenter pancreatic MRI dataset was also introduced with PanSegNet for pancreas segmentation~\cite{zhang2025large}. This cohort was later expanded into Cyst-X, which benchmarked DenseNet121 and handcrafted texture features extracted from the original and wavelet-filtered MRI for IPMN risk stratification~\cite{pan2025cyst,pan2025ipmn}.
	
	\noindent\textbf{Frequency-domain learning:} Frequency-domain representations have been incorporated into deep learning for feature extraction, attention, and image processing. FcaNet used DCT coefficients from convolutional feature maps to compute channel attention~\cite{qin2021fcanet}. A DCT layer was used for respiration-rate estimation from electrocardiograms~\cite{pan2023real}, while a Hadamard-domain convolutional layer was developed for efficient feature extraction~\cite{pan2023hybrid}. A 2D DCT-perceptron further combined learnable soft thresholds with channel mixing in ResNet feature maps~\cite{pan2024multichannel}, and DCT-based representations were used to initialize and compress attention projections in vision transformers~\cite{pan2026discrete}. In medical imaging, frequency information has been exploited for MRI harmonization through spectrum analysis~\cite{guan2022fast} and incorporated into state-space models for medical image segmentation~\cite{ren2026cfg}. For MRI bias correction, \cite{zhu2024probabilistic} introduced PHU-Net, which uses the Hadamard transform to estimate the slowly varying bias field in prostate MRI. This approach was later extended to body MRI with VHU-Net, which adds trainable semi-soft thresholding to suppress high-frequency noise~\cite{zhu2026vhu}. In contrast, ST-DCT transforms the 3D pancreatic MRI crop directly, learns a threshold for each low-frequency DCT coefficient during classifier training, and fuses the thresholded coefficients and full-spectrum band-energy fractions with spatial features for IPMN risk classification.
	
	\section{DenseNet121 with ST-DCT for IPMN Risk Classification}
	
\begin{figure}[!htbp]
		\centering
		\includegraphics[width=\linewidth,height=.79\textheight,keepaspectratio]{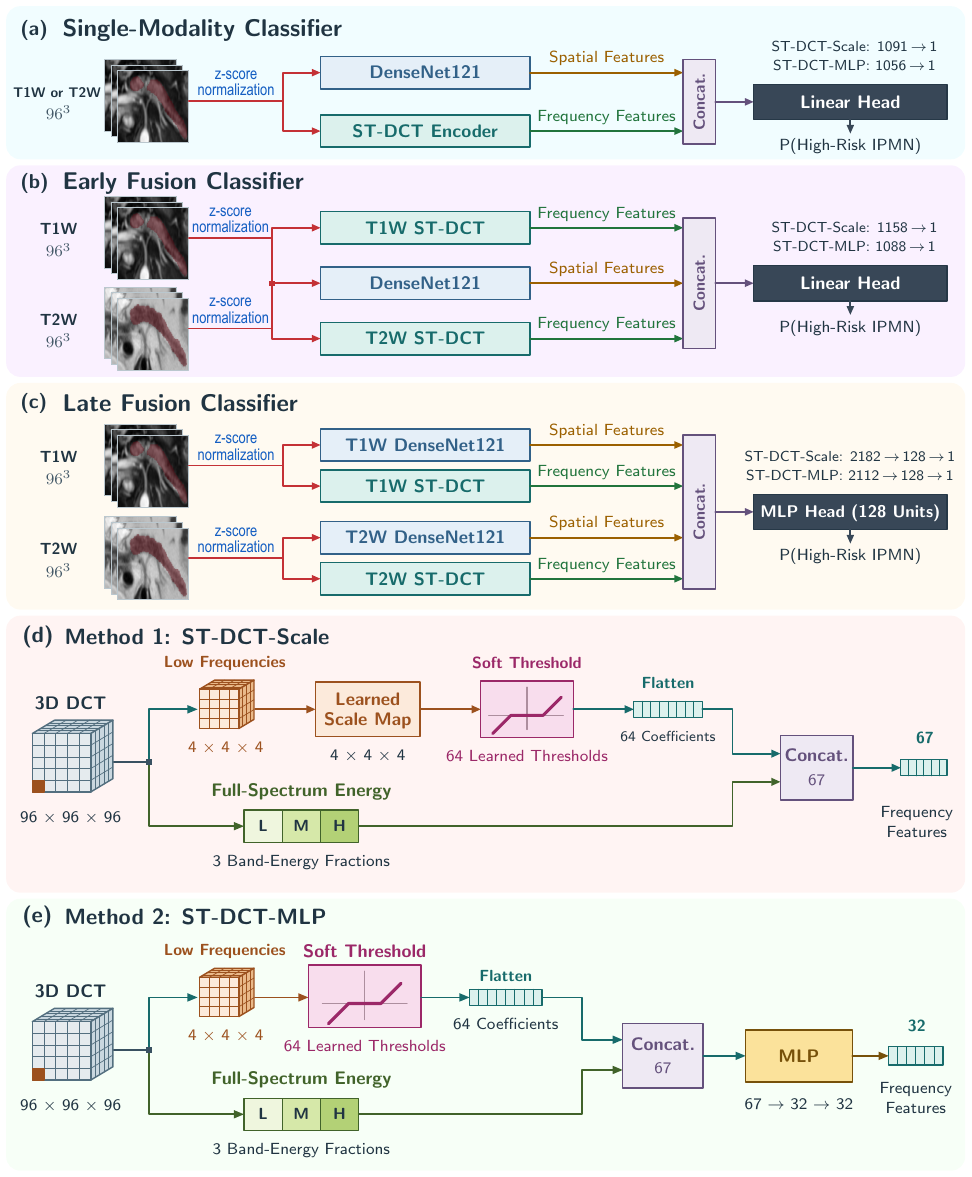}
		\caption{DenseNet121 with ST-DCT for IPMN risk classification. The single-modality classifier (a) and the early fusion classifier (b) use linear heads, while the late fusion classifier (c) uses an MLP head with 128 hidden units. Each classifier can use ST-DCT-Scale (d) or ST-DCT-MLP (e). L, M, and H denote the band-energy fractions for low, mid, and high frequencies, respectively. Numbers indicate tensor dimensions.}
		\label{fig:pipeline}
	\end{figure}

	Our classifier combines spatial features of the pancreas with ST-DCT features that describe intensity variation across each MRI crop. It produces one IPMN risk score from T1W MRI, T2W MRI, or both. Figure~\ref{fig:pipeline} illustrates the classification pipeline.
	
	\subsection{Spatial Feature Extraction}
	We assess IPMN risk using single-modality classifiers for T1W or T2W MRI alone and fusion classifiers for paired T1W and T2W MRI. For a single sequence, we employ a 3D DenseNet121~\cite{huang2017densely} as the spatial encoder (Figure~\ref{fig:pipeline}(a)).
	For paired T1W and T2W inputs $\mathbf{x}_1$ and $\mathbf{x}_2$, early fusion stacks the volumes as channels of one encoder $f$ (Figure~\ref{fig:pipeline}(b)), and late fusion uses two jointly trained encoders $f_1$ and $f_2$ with separate weights and concatenates their pooled features (Figure~\ref{fig:pipeline}(c)):
	\begin{align}
		\mathbf{s}_{\mathrm{early}}  &= f(\mathbf{x}_1 \Vert \mathbf{x}_2), \label{eq:spatial_early}\\
		\mathbf{s}_{\mathrm{late}}   &= f_1(\mathbf{x}_1) \Vert f_2(\mathbf{x}_2), \label{eq:spatial_late}
	\end{align}
	where $\Vert$ denotes concatenation.
	
	\subsection{ST-DCT Frequency Encoding}
	In parallel with spatial feature extraction, each $N\times N\times N$ MRI crop $\mathbf{x}_m$ ($N=96$) is transformed into the frequency domain using an orthonormal 3D type-II DCT~\cite{ahmed1974discrete}. The coefficient at frequency index $\mathbf{q}=(i,j,k)\in\{0,\ldots,N-1\}^3$ is given by
	\begin{equation}
		\begin{split}
			\mathbf{X}_m[i,j,k] &= a_i a_j a_k
			\sum_{h=0}^{N-1}\sum_{w=0}^{N-1}\sum_{d=0}^{N-1} \mathbf{x}_m[h,w,d] \\
			&\quad \times \cos\!\left(\frac{\pi(2h+1)i}{2N}\right)
			\cos\!\left(\frac{\pi(2w+1)j}{2N}\right)
			\cos\!\left(\frac{\pi(2d+1)k}{2N}\right),
		\end{split}
		\label{eq:dct3d}
	\end{equation}
	where $m=1$ and $m=2$ denote T1W and T2W, respectively. For each frequency index $u\in\{i,j,k\}$, the normalization factor is
	\begin{equation}
		a_u =
		\begin{cases}
			\displaystyle\frac{1}{\sqrt{N}}, & u=0, \\[4pt]
			\displaystyle\sqrt{\frac{2}{N}}, & 1\leq u\leq N-1.
		\end{cases}
		\label{eq:dct_normalization}
	\end{equation}
	Then, two sets of features are derived from $\mathbf{X}_m$: Three band-energy fractions are computed from the full spectrum in Section~\ref{sec:Band-Energy Fractions}, and the $4\times4\times4$ low-frequency DCT block $\mathbf{L}_m$ is extracted for soft thresholding in Section~\ref{sec:Learnable Soft Thresholding}.
	
	\subsubsection{Band-Energy Fractions}\label{sec:Band-Energy Fractions}
	\cite{denis2002spectral} grouped 2D DCT coefficients into radial bins according to their distance from the DC component. \cite{guan2022fast} used radial binning to separate low-, mid-, and high-frequency components in the 2D DCT spectrum of each MRI slice. We extend radial binning to the full, unthresholded 3D DCT spectrum of each MRI sequence. Each frequency index $\mathbf{q}$ is assigned to one of three bands according to its normalized radius $r(\mathbf{q})=\frac{\lVert\mathbf{q}\rVert_2}{(N-1)\sqrt{3}}$. The low, mid, and high bands $\{\mathrm{L},\mathrm{M},\mathrm{H}\}$ comprise the index sets $B_{\mathrm{L}}$ ($r(\mathbf{q})<1/3$), $B_{\mathrm{M}}$ ($1/3\leq r(\mathbf{q})<2/3$), and $B_{\mathrm{H}}$ ($r(\mathbf{q})\geq 2/3$), respectively. For each MRI sequence $m$, the fraction of total spectral energy in band $b$ is computed as
	\begin{equation}
		e_{m,b}=\frac{\sum_{\mathbf{q}\in B_b} \mathbf{X}_m[\mathbf{q}]^2}
		{\sum_{\mathbf{q}} \mathbf{X}_m[\mathbf{q}]^2},
		\qquad b\in\{\mathrm{L},\mathrm{M},\mathrm{H}\}.
		\label{eq:band_energy_fraction}
	\end{equation}
	
	\subsubsection{Learnable Soft Thresholding}~\label{sec:Learnable Soft Thresholding}
	The low-frequency DCT block $\mathbf{L}_m$ is filtered by a trainable soft-thresholding function to suppress low-amplitude noise. For sequence $m$, the function is defined as
	\begin{equation}
		S_m(\mathbf{L}_m)=\operatorname{sign}(\mathbf{L}_m)\odot\max\!\left(\lvert\mathbf{L}_m\rvert-\lvert\mathbf{T}_m\rvert,0\right),
		\label{eq:shrink}
	\end{equation}
	where all operations are elementwise and $\odot$ denotes elementwise multiplication. The parameter tensor $\mathbf{T}_m\in\mathbb{R}^{4\times4\times4}$ is learned by backpropagation, and its absolute values provide one nonnegative threshold per coefficient. 
	The thresholded coefficients are flattened into vector form to concatenate with the three band-energy fractions.
	
	\subsubsection{Method 1: ST-DCT-Scale}
	Frequency-specific weighting was previously introduced in a 2D DCT-perceptron layer for ResNets~\cite{pan2024multichannel}. ST-DCT-Scale extends this idea to 3D pancreatic MRI (Figure~\ref{fig:pipeline}(d)). For each sequence $m$, the low-frequency DCT block $\mathbf{L}_m$ is multiplied elementwise by a learnable $4{\times}4{\times}4$ scale map $W_m$. By the DCT convolution theorem~\cite{shen1998dct}, pointwise multiplication in the frequency domain corresponds to symmetric convolution in the spatial domain. Because these low-frequency cosine modes span the entire MRI crop, the learned scale map acts as a global convolutional filter for broad intensity patterns. The scaled coefficients are then soft-thresholded, and the resulting 64 coefficients are combined with the three band-energy fractions and spatial features by the classification head.
	
	\subsubsection{Method 2: ST-DCT-MLP}
	In ST-DCT-Scale, the scale map acts only on the low-frequency DCT coefficients, and the three band-energy fractions pass directly to the classification head. We designed ST-DCT-MLP to learn how these fractions interact with the low-frequency coefficients before classification (Figure~\ref{fig:pipeline}(e)). We apply soft thresholding directly to the 64 low-frequency DCT coefficients and concatenate them with the three band-energy fractions. A sequence-specific MLP with ReLU activations maps these 67 values through a 32-unit hidden layer to 32 frequency features.


	In summary, ST-DCT-Scale learns a separate scaling weight for each low-frequency DCT coefficient and preserves the individual coefficients until the classification head. ST-DCT-MLP jointly encodes the thresholded coefficients and band-energy fractions before fusion with spatial features.
	
	\subsection{Feature Fusion and Classification}
	For single-modality classification, the pooled DenseNet121 features are concatenated with the ST-DCT features from the same MRI sequence. For paired MRI, separate ST-DCT encoders produce one frequency vector for T1W and one for T2W. Both frequency vectors are concatenated with $\mathbf{s}_{\mathrm{early}}$ for early fusion or with $\mathbf{s}_{\mathrm{late}}$ for late fusion. A linear layer maps the combined features to a risk logit for the single-modality and early fusion models. The late fusion head uses a 128-unit hidden layer with ReLU and dropout before the final linear layer. Each additional frequency feature therefore adds one weight to the single-modality or early fusion head and 128 weights to the late fusion head. With either encoder, ST-DCT adds less than 0.08\% to the trainable parameter count of the corresponding DenseNet121 classifier in all three settings (Table~\ref{tab:parameters}).
	
	\begin{table}[tb]
		\floatconts
		{tab:parameters}%
		{\caption{ST-DCT increased the number of trainable parameters in DenseNet121 by less than 0.08\%. The DenseNet121 baseline has approximately 11 million parameters in the single-modality and early fusion models and 23 million in the late fusion model. Classification head reports the additional weights connecting the frequency features to the linear heads in Figure~\ref{fig:pipeline}(a) and (b) or the MLP head in Figure~\ref{fig:pipeline}(c).}}%
		{\begin{tabular}{@{}lcccccc@{}}
				\toprule
				& \multicolumn{2}{c}{\textbf{Single-modality}} & \multicolumn{2}{c}{\textbf{Early fusion}} & \multicolumn{2}{c}{\textbf{Late fusion}} \\
				\cmidrule(lr){2-3}\cmidrule(lr){4-5}\cmidrule(lr){6-7}
				\textbf{Module} & Scale & MLP & Scale & MLP & Scale & MLP \\
				\midrule
				\multicolumn{7}{@{}l}{\textbf{ST-DCT encoder}} \\
				\quad Learned scale map& 64 & -- & 128 & -- & 128 & -- \\
				\quad Soft thresholds & 64 & 64 & 128 & 128 & 128 & 128 \\
				\quad MLP & -- & 3,232 & -- & 6,464 & -- & 6,464 \\
				\textbf{Classification head} & 67 & 32 & 134 & 64 & 17,152 & 8,192 \\
				\midrule
				\textbf{Total additional parameters} & 195 & 3,328 & 390 & 6,656 & 17,408 & 14,784 \\
				\bottomrule
		\end{tabular}}
	\end{table}
	
	\section{Experiments}
	
	\subsection{Dataset and Training}
	We evaluated models on the Cyst-X broad binary classification dataset~\cite{pan2025cyst}. Paired T1W and T2W volumes were available for 629 patients. An additional 23 patients had only a T1W volume and 26 had only a T2W volume. We used the paired volumes for fusion and all available volumes for the T1W and T2W analyses, which included 652 and 655 patients, respectively. We followed the Cyst-X protocol for preprocessing, data splitting, model training, classification threshold calibration, and evaluation. We z-scored the nonzero voxel intensities within each pancreatic MRI crop before resizing it to $96^3$ voxels. Each fold comprised separate training, validation, and test sets. We pooled patients across centers for internal five-fold testing and held out one center at a time for external testing. We trained each model configuration once per fold using the same fixed random seed as in Cyst-X. We fitted model weights on the training set and selected the checkpoint with the highest validation AUC. In each fold, we selected the threshold that maximized validation sensitivity while maintaining at least 90\% validation specificity. We applied this threshold to the held-out test set to compute accuracy, sensitivity, and specificity. For global AUC, we combined the patient-level risk scores and reference labels from all seven held-out centers and computed a single ROC AUC. For center-macro AUC, we calculated AUC separately at each center and took the unweighted mean. We ran 1,000 bootstrap iterations, resampling patients with replacement within each test fold for mean internal AUC and from the pooled cohort for global external AUC. The 2.5th and 97.5th percentiles of the valid estimates defined the 95\% confidence limits.
	
	\begin{table}[htbp]
		\floatconts
		{tab:densenet}%
		{\caption{DenseNet121 with and without ST-DCT on paired and single-modality MRI. Internal results are reported as mean $\pm$ standard deviation (SD) across five folds. External AUC is reported as global AUC (center-macro AUC). The 95\% confidence interval (CI) is for mean AUC in internal testing and global AUC in external testing. Accuracy (ACC), sensitivity (Sens), and specificity (Spec) use validation-selected thresholds. \textcolor{AucHigher}{Red} and \textcolor{AucLower}{blue} indicate higher and lower AUC, respectively, relative to the corresponding backbone alone.}}%
		{\setlength{\tabcolsep}{2.9pt}\setlength{\aboverulesep}{0.15ex}\setlength{\belowrulesep}{0.15ex}\begin{tabular}{lccccc}
				\toprule
				\bfseries Model & \bfseries AUC (\%) & \bfseries 95\% CI (\%) & \bfseries ACC (\%) & \bfseries Sens (\%) & \bfseries Spec (\%) \\
				\midrule
				\multicolumn{6}{l}{\textbf{T1W}\enspace internal five-fold testing (149 high-risk, 503 non-high-risk)}\\
				\textbf{DenseNet121} & $78.67{\pm}4.02$ & [74.41,\,82.50] & $79.28{\pm}3.18$ & $46.96{\pm}2.48$ & $88.83{\pm}3.77$ \\
				\enspace +ST-DCT-Scale & \textcolor{AucHigher}{$78.87{\pm}4.76$} & \textcolor{AucHigher}{[74.45,\,82.68]} & $79.14{\pm}1.57$ & $47.04{\pm}13.66$ & $88.67{\pm}4.44$ \\
				\enspace +ST-DCT-MLP & \textcolor{AucHigher}{$80.68{\pm}5.27$} & \textcolor{AucHigher}{[76.66,\,84.36]} & $78.98{\pm}3.97$ & $51.63{\pm}3.86$ & $87.06{\pm}4.64$ \\
				\midrule
				\multicolumn{6}{l}{\textbf{T1W}\enspace external leave-one-center-out testing (149 high-risk, 503 non-high-risk)}\\
				\textbf{DenseNet121} & 71.35~(74.22) & [66.49,\,76.20] & 78.68 & 47.65 & 87.87 \\
				\enspace +ST-DCT-Scale & \textcolor{AucHigher}{73.64}~\textcolor{AucLower}{(72.20)} & \textcolor{AucHigher}{[69.17,\,77.89]} & 77.45 & 44.30 & 87.28 \\
				\enspace +ST-DCT-MLP & \textcolor{AucLower}{70.05}~\textcolor{AucHigher}{(74.24)} & \textcolor{AucLower}{[65.12,\,74.83]} & 78.99 & 39.60 & 90.66 \\
				\midrule
				\multicolumn{6}{l}{\textbf{T2W}\enspace internal five-fold testing (152 high-risk, 503 non-high-risk)}\\
				\textbf{DenseNet121} & $81.28{\pm}2.44$ & [77.28,\,85.22] & $81.07{\pm}3.14$ & $57.98{\pm}5.34$ & $88.09{\pm}4.39$ \\
				\enspace +ST-DCT-Scale & \textcolor{AucHigher}{$83.18{\pm}4.30$} & \textcolor{AucHigher}{[78.90,\,86.74]} & $82.45{\pm}2.12$ & $61.89{\pm}8.57$ & $88.67{\pm}1.85$ \\
				\enspace +ST-DCT-MLP & \textcolor{AucHigher}{$82.48{\pm}2.63$} & \textcolor{AucHigher}{[78.25,\,86.41]} & $82.31{\pm}3.75$ & $57.31{\pm}7.35$ & $89.89{\pm}4.39$ \\
				\midrule
				\multicolumn{6}{l}{\textbf{T2W}\enspace external leave-one-center-out testing (152 high-risk, 503 non-high-risk)}\\
				\textbf{DenseNet121} & 77.49~(71.18) & [73.17,\,81.44] & 78.32 & 51.32 & 86.48 \\
				\enspace +ST-DCT-Scale & \textcolor{AucHigher}{80.60~(72.74)} & \textcolor{AucHigher}{[76.27,\,84.84]} & 81.07 & 54.61 & 89.07 \\
				\enspace +ST-DCT-MLP & \textcolor{AucHigher}{81.16~(77.08)} & \textcolor{AucHigher}{[77.23,\,84.85]} & 82.60 & 59.87 & 89.46 \\
				\midrule
				\multicolumn{6}{l}{\textbf{Early fusion}\enspace internal five-fold testing (142 high-risk, 487 non-high-risk)}\\
				\textbf{DenseNet121} & $80.79{\pm}5.44$ & [76.39,\,84.84] & $80.62{\pm}3.20$ & $45.69{\pm}6.76$ & $90.78{\pm}2.78$ \\
				\enspace +ST-DCT-Scale & \textcolor{AucLower}{$80.58{\pm}2.18$} & \textcolor{AucLower}{[76.43,\,84.17]} & $79.69{\pm}1.98$ & $47.76{\pm}7.50$ & $88.93{\pm}2.46$ \\
				\enspace +ST-DCT-MLP & \textcolor{AucHigher}{$82.87{\pm}3.28$} & \textcolor{AucHigher}{[79.07,\,86.54]} & $81.10{\pm}2.91$ & $50.60{\pm}7.71$ & $89.96{\pm}2.78$ \\
				\midrule
				\multicolumn{6}{l}{\textbf{Early fusion}\enspace external leave-one-center-out testing (142 high-risk, 487 non-high-risk)}\\
				\textbf{DenseNet121} & 78.06~(69.89) & [73.91,\,81.89] & 76.47 & 57.04 & 82.14 \\
				\enspace +ST-DCT-Scale & \textcolor{AucLower}{78.04}~\textcolor{AucHigher}{(71.72)} & \textcolor{AucLower}{[73.64,\,81.94]} & 76.31 & 56.34 & 82.14 \\
				\enspace +ST-DCT-MLP & \textcolor{AucHigher}{78.40~(72.86)} & \textcolor{AucHigher}{[74.17,\,82.22]} & 77.42 & 57.04 & 83.37 \\
				\midrule
				\multicolumn{6}{l}{\textbf{Late fusion}\enspace internal five-fold testing (142 high-risk, 487 non-high-risk)}\\
				\textbf{DenseNet121} & $78.06{\pm}6.57$ & [73.49,\,81.99] & $77.69{\pm}2.78$ & $36.39{\pm}10.71$ & $89.74{\pm}2.19$ \\
				\enspace +ST-DCT-Scale & \textcolor{AucHigher}{$80.72{\pm}3.58$} & \textcolor{AucHigher}{[76.09,\,84.78]} & $81.44{\pm}1.67$ & $45.18{\pm}12.95$ & $92.01{\pm}3.10$ \\
				\enspace +ST-DCT-MLP & \textcolor{AucHigher}{$82.72{\pm}5.25$} & \textcolor{AucHigher}{[78.20,\,86.57]} & $82.06{\pm}2.90$ & $55.06{\pm}8.69$ & $89.97{\pm}2.45$ \\
				\midrule
				\multicolumn{6}{l}{\textbf{Late fusion}\enspace external leave-one-center-out testing (142 high-risk, 487 non-high-risk)}\\
				\textbf{DenseNet121} & 75.03~(69.74) & [70.23,\,79.63] & 78.22 & 52.82 & 85.63 \\
				\enspace +ST-DCT-Scale & \textcolor{AucHigher}{76.35~(74.03)} & \textcolor{AucHigher}{[71.47,\,80.45]} & 82.99 & 58.45 & 90.14 \\
				\enspace +ST-DCT-MLP & \textcolor{AucLower}{74.79}~\textcolor{AucHigher}{(75.14)} & \textcolor{AucLower}{[70.03,\,79.17]} & 79.49 & 59.86 & 85.22 \\
				\bottomrule
		\end{tabular}}
	\end{table}
	
	\subsection{Internal and External AUC Gains with ST-DCT on DenseNet121}
	Table~\ref{tab:densenet} compares the two ST-DCT encoders with the DenseNet121 baseline from Cyst-X~\cite{pan2025cyst}. In internal five-fold testing, ST-DCT-MLP yielded a higher mean AUC than the baseline in all four MRI settings. Its largest gain was in late fusion (78.06\% to 82.72\%), which brought late fusion close to early fusion with the same encoder (82.87\%). ST-DCT-MLP achieved higher mean AUC than ST-DCT-Scale for T1W and both fusion settings. On T2W, ST-DCT-Scale achieved the highest mean AUC (83.18\%), followed by ST-DCT-MLP (82.48\%) and DenseNet121 (81.28\%). These AUC gains were achieved with less than a 0.08\% increase in trainable parameters relative to DenseNet121 (Table~\ref{tab:parameters}).
	
\begin{figure}[!htbp]
		\centering
		\subfloat[T1W]{\includegraphics[width=1\linewidth]{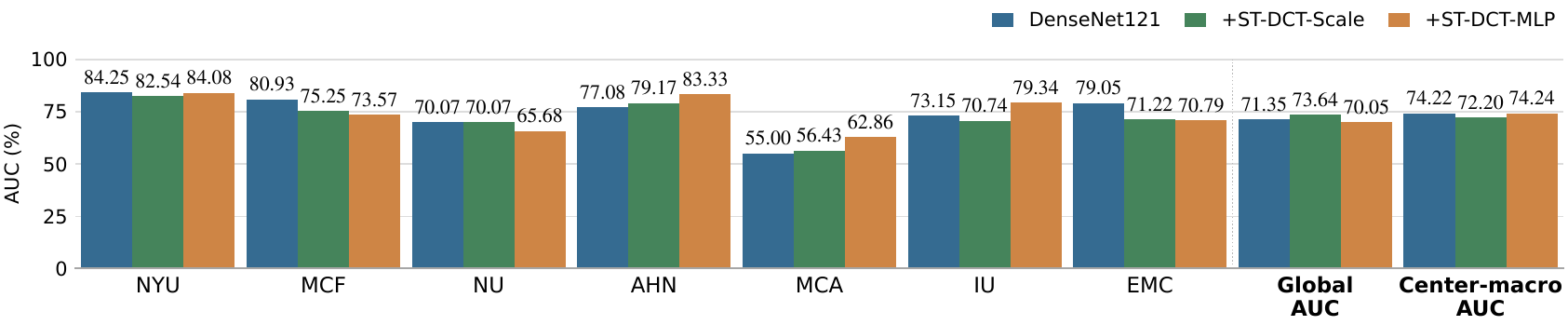}}\par
		\subfloat[T2W]{\includegraphics[width=1\linewidth,trim=0 0 0 17bp,clip]{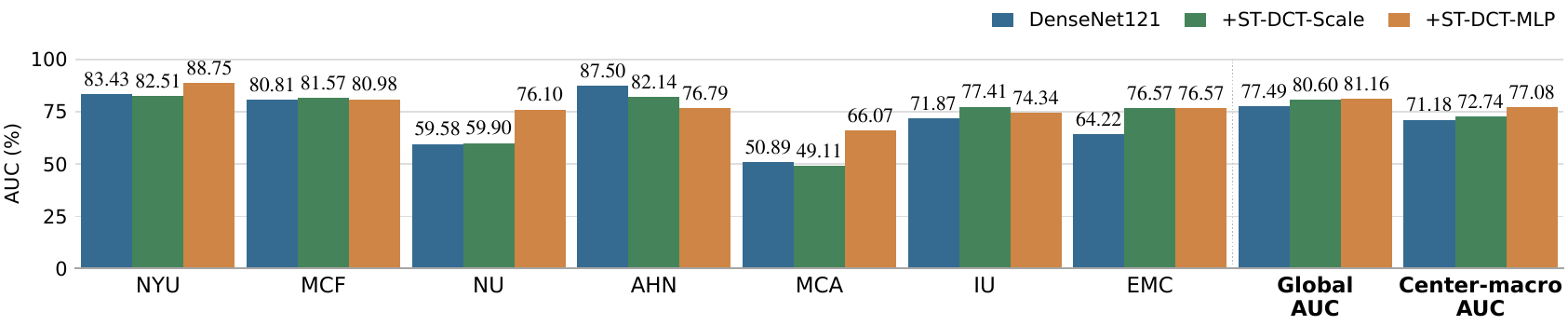}}\par
		\subfloat[Early Fusion]{\includegraphics[width=1\linewidth,trim=0 0 0 17bp,clip]{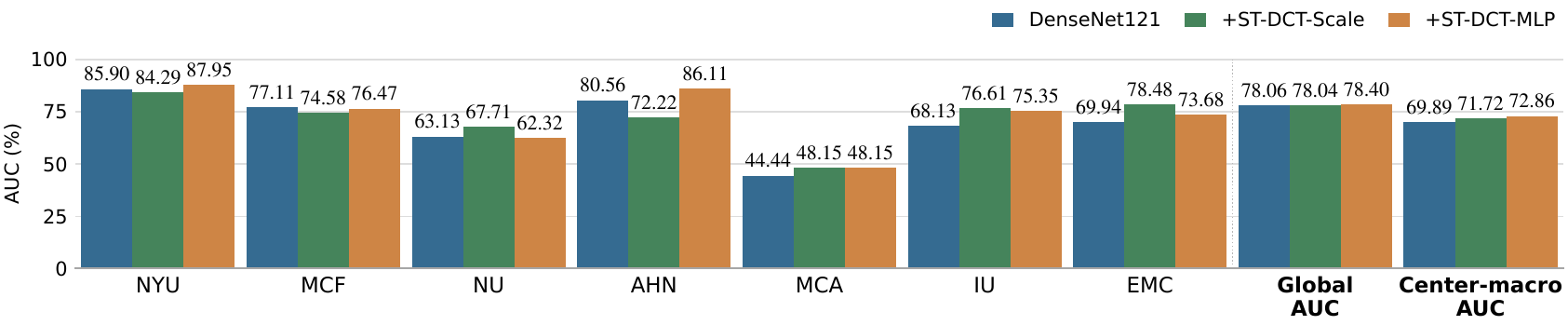}}\par
		\subfloat[Late Fusion]{\includegraphics[width=1\linewidth,trim=0 0 0 17bp,clip]{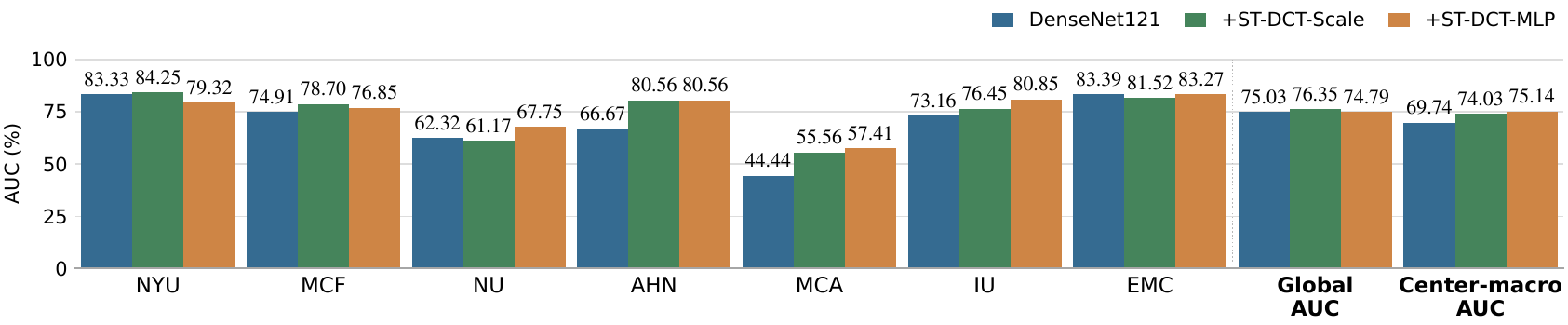}}
		\caption{AUC for DenseNet121 with and without ST-DCT in leave-one-center-out testing. For each MRI setting, both global AUC and center-macro AUC were improved over DenseNet121, each by at least one of the two ST-DCT encoders. The centers are New York University Langone Health (NYU), Mayo Clinic Florida (MCF), Allegheny Health Network (AHN), Northwestern University (NU), Mayo Clinic Arizona (MCA), Istanbul University Faculty of Medicine (IU), and Erasmus Medical Center (EMC).}
		\label{fig:center_performance}
	\end{figure}

	In leave-one-center-out testing, the effects of ST-DCT varied across MRI settings. On T1W, ST-DCT-Scale improved global AUC from 71.35\% to 73.64\%, whereas ST-DCT-MLP achieved a similar center-macro AUC to the baseline (74.24\% versus 74.22\%) but a lower global AUC (70.05\%). The most consistent gains were observed on T2W, where both encoders improved global and center-macro AUC. In particular, ST-DCT-MLP increased global AUC from 77.49\% to 81.16\% and center-macro AUC from 71.18\% to 77.08\%. For early fusion, ST-DCT-MLP modestly improved global AUC from 78.06\% to 78.40\% and center-macro AUC from 69.89\% to 72.86\%. For late fusion, ST-DCT-Scale improved both global and center-macro AUC, while ST-DCT-MLP increased center-macro AUC from 69.74\% to 75.14\% despite a global AUC close to the baseline (74.79\% versus 75.03\%). Figure~\ref{fig:center_performance} presents the external AUCs for individual centers.
	
	\subsection{Ablation of Soft Thresholding and Band-Energy Fractions}\label{sec:ablation}
	
\begin{figure}[tb]
		\centering
		\subfloat[Early Fusion.]{%
			\includegraphics[width=0.49\linewidth]{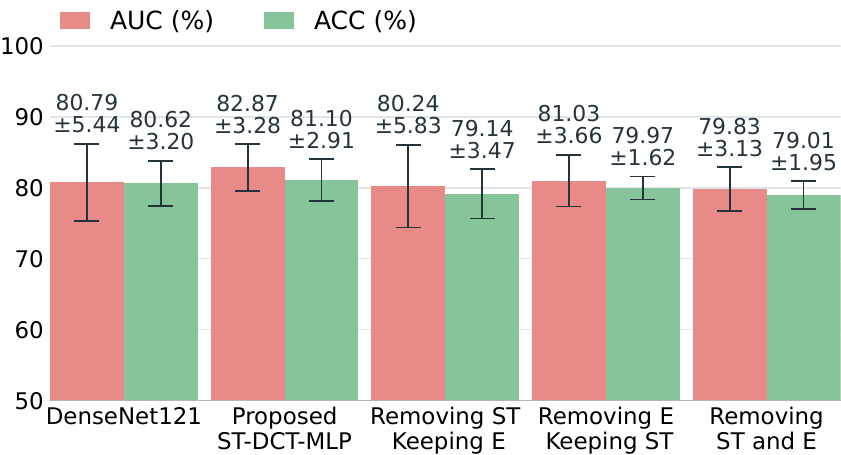}%
		}
		\subfloat[Late Fusion.]{%
			\includegraphics[width=0.49\linewidth]{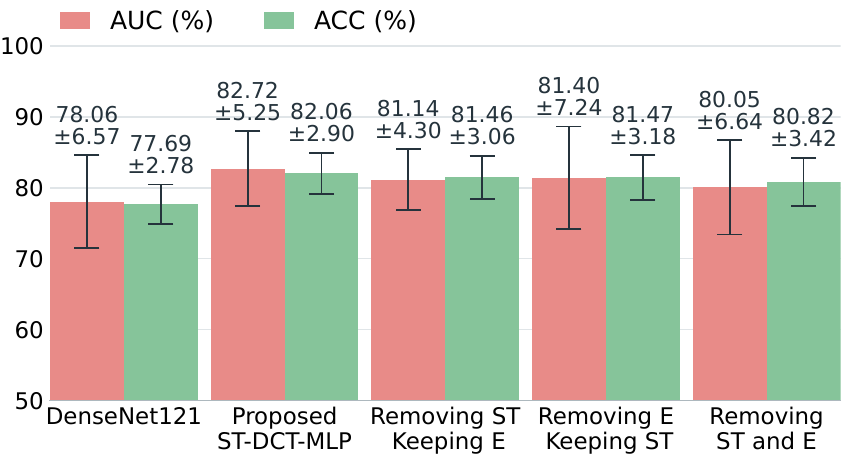}%
		}
		\caption{Ablation of soft thresholding and band-energy fractions. Removing soft thresholding (ST) or band-energy fractions (E) reduced mean internal AUC, and removing both reduced it further.}
		\label{fig:st_energy_ablation}
	\end{figure}

	Figure~\ref{fig:st_energy_ablation} shows the effects of removing soft thresholding (ST) and band-energy fractions (E) from ST-DCT-MLP. The proposed ST-DCT-MLP achieved mean internal AUCs of 82.87\% and 82.72\% for early and late fusion, respectively. Removing soft thresholding reduced the AUC to 80.24\% for early fusion and 81.14\% for late fusion. When soft thresholding was retained but the band-energy fractions were removed, the AUC decreased to 81.03\% and 81.40\%, respectively. Removing both components further reduced the AUC to 79.83\% for early fusion and 80.05\% for late fusion. These results indicate that both soft thresholding and band-energy fractions contribute to the performance of ST-DCT-MLP, with soft thresholding providing the larger individual contribution.
	
	\FloatBarrier
	
	\section{Conclusion}
	
	In this work, we introduced two ST-DCT encoders that combine global frequency information with DenseNet121 spatial features to identify high-risk IPMN on MRI. Both encoders achieved higher global and center-macro AUC on T2W MRI at held-out centers, suggesting that frequency features complement the spatial features learned from this sequence. This retrospective study evaluated a single binary risk classification task. Some centers contributed few patients in one risk group, limiting the precision of their AUC estimates. The observed AUC differences between models are descriptive because we did not perform paired statistical tests. In future work, we will extend ST-DCT to pancreas segmentation and other MRI tasks.
	
	\midlacknowledgments{This work was supported by NIH grants K99EB039097 and R01CA246704.}
	
	

	\bibliography{ref}
	
\end{document}